\documentclass[letter]{aa}  

\usepackage{graphicx}
\usepackage{txfonts}
\usepackage{lipsum}
\usepackage{subcaption}
\usepackage{multirow}
\usepackage{lscape}
\usepackage{placeins}   
\usepackage{xcolor}
\usepackage{chemformula}
\usepackage{siunitx}
\usepackage[normalem]{ulem}

\definecolor{bblue}{HTML}{002099} 
\definecolor{ggren}{HTML}{00693E} 
\definecolor{referee}{HTML}{1B5E20} 
\usepackage[breaklinks,colorlinks,citecolor=bblue,linkcolor=bblue,urlcolor=bblue]{hyperref}

\newcommand{\kms}{km\,s$^{-1}$}
\newcommand{\Msun}{\rm M_\odot}
\newcommand{\htwo}{H$_2$}

\defcitealias{Ogle2024}{O24}
\defcitealias{Lopez2025A&A...704A..88L}{L25}

\begin{document}

    \title{Gentle feedback in M58:\\Jet-driven shocks couple efficiently to molecular gas}
        \author{I.\,E.\,L\'opez\inst{\ref{ins:oas}}\thanks{e-mail: ivan.lopez@inaf.it}
        \and
        E.\,Bertola\inst{\ref{ins:arcetri}}
        \and
        P.\,Ogle\inst{\ref{ins:stsci}}
        \and
        B.\,Sebastian\inst{\ref{ins:stsci}}
        \and
        G.\,Chartas\inst{\ref{ins:charleston}}
        \and
        M.\,V.\,Zanchettin\inst{\ref{ins:iaps}}
        \and
        V.\,Reynaldi\inst{\ref{ins:ialp},\ref{ins:obser}}
        \and
        M.\,Brusa\inst{\ref{ins:difa},\ref{ins:oas}}
        \and
        R.\,D.\,Baldi\inst{\ref{ins:ira}}
        \and
        F.\,Shi\inst{\ref{ins:oar}}
        \and
        S.\,Sotira\inst{\ref{ins:difa},\ref{ins:oas}}
        \and
        I.\,Ruffa\inst{\ref{ins:arcetri}}
        }

    \institute{
            INAF - Osservatorio di Astrofisica e Scienza dello Spazio di Bologna, via Gobetti 93/3, 40129, Bologna, Italy\label{ins:oas}
            \and
            INAF - Osservatorio Astrofisico di Arcetri, largo E. Fermi 5, 50127, Firenze, Italy\label{ins:arcetri}
            \and
            Space Telescope Science Institute, 3700 San Martin Drive, Baltimore, MD, 21218, USA\label{ins:stsci}    
            \and
            Department of Physics and Astronomy, College of Charleston, Charleston, SC, 29424, USA\label{ins:charleston}
            \and 
            INAF -- Istituto di Astrofisica e Planetologia Spaziali, Via Fosso del Cavaliere 100, 00133 Rome, Italy \label{ins:iaps}
            \and
            Instituto de Astrofísica de la Plata (CONICET—UNLP), Paseo del Bosque, 1900, La Plata, Argentina\label{ins:ialp}  
            \and
            Facultad de Ciencias Astronómicas y Geofísicas, Universidad Nacional de La Plata, Paseo del Bosque, 1900, La Plata, Argentina\label{ins:obser} 
            \and
            Dipartimento di Fisica e Astronomia "Augusto Righi", Università di Bologna, via Gobetti 93/2, 40129, Bologna, Italy \label{ins:difa}
            \and
            INAF - Istituto di Radioastronomia, via Gobetti 101, 40129, Bologna, Italy\label{ins:ira}
            \and
            INAF - Osservatorio Astronomico di Roma, Via Frascati 33, 00078, Monte Porzio Catone (Roma), Italy \label{ins:oar}
            }

    \date{Received 6 November 2026 / Accepted 2 December 2026}
 
    \abstract
    {Feedback models require active galactic nuclei (AGN) to transfer energy to the surrounding gas, but how this energy spreads across the phases of the interstellar medium is poorly known, especially in the low-accretion AGN that dominate the population.}
    {We examine how the bubble inflated by the low-power jet of the low-accretion AGN in M58 transfers energy to each gas phase.}
    {Using JWST, HST, ALMA, \textit{Chandra}, and VLA data, we modelled the bubble as a flattened ellipsoid ($1.6$\,$\times$\,$1.0$\,$\times$\,$0.5$\,kpc), estimated its hot-gas thermal energy, and measured the kinetic energy in non-rotational motions and turbulence across the ionised, warm, and cold molecular gas. We used shock-speed constraints to estimate the fraction of shock energy transferred to each phase.}    
    {The bubble holds adiabatic 0.8\,keV gas with $1.6\times10^{55}$\,erg of thermal energy and a 35--70\,Myr cooling time, exceeding its 5--8\,Myr dynamical age. Its enthalpy is $\sim$0.5\% of the jet energy, and the gas pressure is 400 times too low to drive the observed shocks, which the jet must drive locally. In the central kiloparsec, each molecular phase stores four to five times the local hot-gas thermal energy as kinetic energy. Shocks transfer 20--35\% of their energy to each molecular phase but only 0.3\% to ionised gas.}
    {Before escaping the disc, the jet deposits energy that stirs and heats the molecular gas rather than expelling it, matching simulations where jet-inflated bubbles shock dense disc gas away from the jet axis.}
    \titlerunning{Gentle feedback in M58}
\maketitle
\nolinenumbers

\vspace{-2.5em}

\section{Introduction}
\label{sec:intro}

Supermassive black holes inject energy into their host galaxies, influencing their evolution \citep{HeckmanBest14}. Cosmological simulations reproduce the observed galaxy population when a few to tens of percent of the energy released by active galactic nuclei (AGN) couples to the gas \citep{Somerville2015ARA&A..53...51S}. This feedback is commonly divided into two modes: the quasar mode, where a luminous nucleus drives winds that expel cold gas and suppress star formation, and maintenance mode, where jets inflate hot cavities in the halo, preventing gas from cooling onto the galaxy \citep{HarrisonRamos2024Galax..12...17H}. However, the clearest observable signatures come from powerful feedback, potentially biasing our view of the impact of weaker activity.

Supermassive black holes spend up to 95\% of their lifetimes in low-accretion states \citep{Novak2011ApJ...737...26N}, where radiatively inefficient flows release energy mainly via jets and winds \citep{YuanNarayan2014ARA&A..52..529Y}. Unlike powerful jets reaching the halo, weaker jets deposit energy inside host galaxies, transferring 10--20\% of their power to the surrounding gas as kinetic energy in simulations \citep{Mukherjee2025Galax..13..102M} and cumulatively rivalling powerful episodes \citep{Igo2025A&A...697A.196I}. Yet unlike luminous AGN that exhibit a central cold molecular gas deficit, low-accretion AGN retain their central reservoirs \citep{Garcia2024A&A...689A.347G}, leaving the fate of this energy unclear.

Simulations show that jet-inflated bubbles drive shocks and turbulence up to kiloparsecs from the jet axis, depositing energy into warm dense gas; warm \ch{H2} ($>$100\,K) thus offers a promising tracer of jet--gas coupling, though current simulations cannot predict its emission without molecular chemistry \citep{Mukherjee2025Galax..13..102M}. Observations confirm that jets shock warm \ch{H2} \citep{2010ApJ...724.1193O} and drive off-axis turbulence in the ionised gas \citep[][]{venturi21}, but their impact on the molecular gas varies: from expelling 5\% of the central reservoir in ESO\,420-G13 \citep{JAFO2026A&A...714A.139F} to clearing most of it in B2\,0258+35 \citep{Murthy2022NatAs...6..488M}, whereas in 3C\,305 shocked gas radiates most of the jet power \citep{Sebastian2026ApJ..1006..247S}.

\begin{figure*}[t]
\centering
\includegraphics[width=0.9\textwidth]{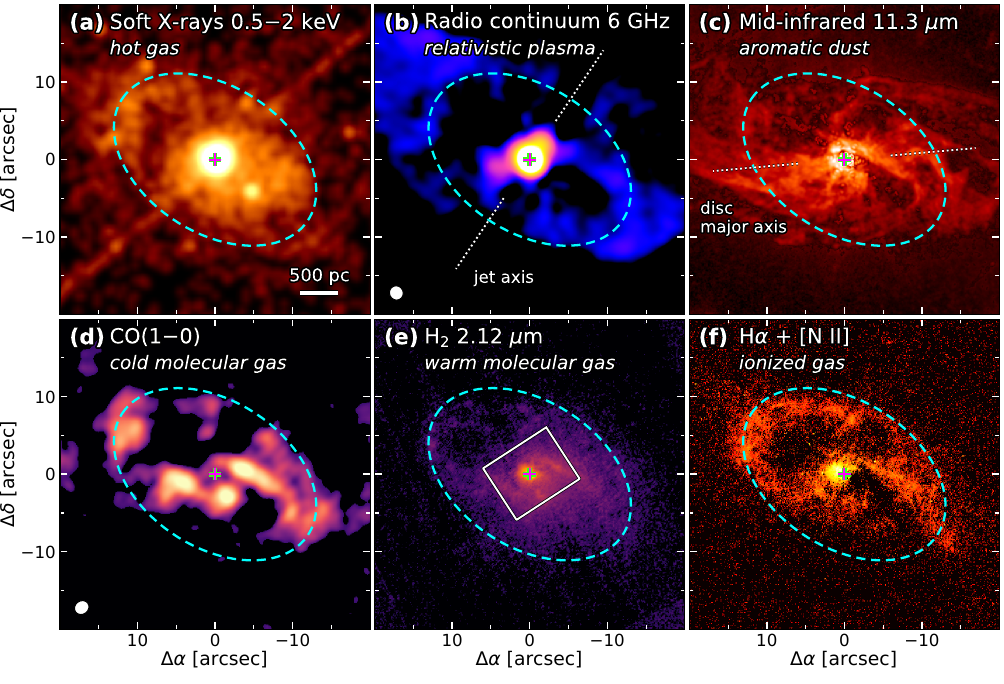}
\caption{Multi-phase view of the central 4\,kpc of M58. (a) Soft X-rays (0.5--2\,keV; \textit{Chandra}/ACIS-S). (b) Radio continuum at 6\,GHz (VLA), smoothed to a 1\farcs9 effective beam (lower-left ellipse). (c) Dust at 11.3\,$\mu$m (JWST/MIRI F1130W). (d) CO(1--0) at 115\,GHz (ALMA; beam at lower left). (e) \ch{H2} 1--0\,S(1) at 2.12\,$\mu$m (JWST/NIRCam F212N; solid rectangle: field of the JWST integral-field \ch{H2} maps). (f) H$\alpha$+[N\,{\sc ii}] at 6563\,\AA\ (HST/WFC3 F657N). The cross marks the AGN, and the dashed cyan ellipse shows the projected bubble model (Sect.~\ref{sec:bubble}). Dotted lines in panels b and c mark the jet axis and disc major axis, respectively. North is up; east is left.}
\label{fig:multiphase}
\end{figure*}

M58 (NGC\,4579) offers a contrasting case. This massive spiral ($M_\star$\,$\simeq$\,$1.5\times10^{11}\,\Msun$; \citealt{Ogle2024}, hereafter \citetalias{Ogle2024}) hosts a LINER-type AGN \citep[$\lambda_\mathrm{Edd}$\,$\sim$\,$10^{-4}$; $L_\mathrm{bol}$\,$\sim$\,$1.4\times10^{42}$\,erg\,s$^{-1}$;][]{Lopez2024A&A...692A.209L} and a weak radio jet that extends $\gtrsim$\,$7$\,kpc into the halo and suppresses star formation in the inner disc ($P_\mathrm{jet}$\,$\sim$\,$2\times10^{43}$\,erg\,s$^{-1}$; \citetalias{Ogle2024}). Previous JWST work showed that slow shocks heat warm \ch{H2} in situ without driving a large-scale molecular outflow (\citealt{Lopez2025A&A...704A..88L}, hereafter \citetalias{Lopez2025A&A...704A..88L}). In this work, we measure how efficiently the jet-driven shocks couple to each gas phase, showing where the energy can be stored in low-accretion feedback.

\vspace{-1em}

\section{Data}
\label{sec:data}

Figure~\ref{fig:multiphase} shows the \textit{Chandra}, VLA, JWST, ALMA, and HST images that trace different gas phases. We also used JWST NIRSpec and MIRI/MRS integral-field spectroscopy \citepalias{Lopez2025A&A...704A..88L}, which resolve pure rotational \ch{H2} S(1)--S(15) and ionised-gas [Ne\,{\sc ii}]\,12.81\,$\mu$m and [Ne\,{\sc iii}]\,15.56\,$\mu$m emission across the central kiloparsec. We adopted a distance of 21\,Mpc, a kinematic disc position angle of $95\degr$ (east of north), and an inclination of $36\degr$ \citep{GarciaBurrillo2009A&A...496...85G}. In Appendix~\ref{app:xray} we list the observations and describe their analysis.

\vspace{-1em}

\section{A jet-inflated bubble in the disc}
\label{sec:bubble}

Diffuse soft X-ray and 6\,GHz emission define an elongated structure at PA\,$=57\pm3\degr$, with soft X-rays filling most of a hollow surrounded by radio emission that peaks in two caps beyond its ends (Fig.~\ref{fig:multiphase}a,b). Its major axis is offset by $\sim40\degr$ from the disc major axis and is nearly perpendicular to the VLA radio jet (PA\,$\simeq146\degr$, as the parsec-scale e-MERLIN jet; \citetalias{Lopez2025A&A...704A..88L}). De-projected into the disc plane, its axis ratio is $b/a=0.55\pm0.07$ below the expected value for a circular structure in the disc plane, confirming its intrinsic elongation (Appendix~\ref{app:shape}). Although the structure aligns with the large-scale stellar bar (PA\,$=56\pm5\degr$; \citealt{GarciaBurrillo2009A&A...496...85G}), the bar cannot supply the energy that excites the gas (\citetalias{Lopez2025A&A...704A..88L}). 

We interpreted this morphology as a jet-inflated bubble and modelled it as an AGN-centred ellipsoid. Its projected semi-axes ($14\farcs3\times9\farcs4$) correspond to a flattened bubble with in-plane semi-axes of 1.6$\times$1\,kpc and an assumed vertical semi-axis of 0.5\,kpc, which is favoured but not fully constrained (App.~\ref{app:shape}).

Dust lanes extend past the bubble (Fig.~\ref{fig:multiphase}c), which encompasses both cold molecular gas and more diffuse warm \ch{H2} emission (Fig.~\ref{fig:multiphase}d,e). Warm \ch{H2} fills much of the bubble interior, especially to the west, and brightens along inner dust lanes, suggesting in situ excitation where the jet-driven disturbance encounters the disc. H$\alpha$ emission peaks near the centre and inner dust lanes, forming a ring near the bubble periphery (Fig.~\ref{fig:multiphase}f). This morphology supports the scenario proposed by \citetalias{Ogle2024} and \citetalias{Lopez2025A&A...704A..88L}: The jet escapes the disc, while lateral shocks propagate through the gas-rich disc, inflating a bubble roughly perpendicular to the jet and driving turbulence (Fig.~\ref{fig:observables}), as seen in other systems \citep[e.g.][]{venturi21}.

\vspace{-1em}

\section{The hot phase}
\label{sec:hot}

The \textit{Chandra} spectrum of the projected bubble is well fitted by two thermal components (0.25 and 0.76\,keV) and a power law from the wings of the nuclear point-spread function and unresolved binaries (Appendix~\ref{app:xray}). In pressure equilibrium, both components of the hot gas share $P/k\simeq8\times10^{5}$\,K\,cm$^{-3}$ and together have a mass of $5.5\times10^{6}\,\Msun$, a thermal energy of $E_{\rm th}\simeq1.6\times10^{55}$\,erg, and an enthalpy of $\frac{5}{2}PV\simeq2.7\times10^{55}$\,erg.

Three properties of this hot gas constrain our feedback model. First, the bubble is adiabatic. Its 35--70\,Myr cooling time exceeds its dynamical age, $t_{\rm dyn}=a/v_{\rm s}\simeq5$--8\,Myr, for a shock speed $v_{\rm s}=200$\,\kms\ (Sect.~\ref{sec:coupling}). Second, its power, $\frac{5}{2}PV/t_{\rm dyn}\simeq1.1\times10^{41}$\,erg\,s$^{-1}$, is $\sim$8\% of $L_{\rm bol}$ but only $\sim$0.5\% of the jet power, indicating that most jet energy escapes the bubble. Third, the hot gas cannot drive the shocks in the ionised and molecular phases \citepalias{Ogle2024,Lopez2025A&A...704A..88L}. A 200\,\kms\ shock in the ionised gas with $n\simeq100$\,cm$^{-3}$ requires a pressure of $P/k\simeq3\times10^{8}$\,K\,cm$^{-3}$, about 400 times the observed hot-gas pressure, which can only drive motions of 10\,\kms. The shocks must therefore be driven by the jet's localised ram pressure as it interacts with the interstellar medium (ISM) before escaping the host, while hot gas fills the bubble quasi-statically.

\vspace{-1em}

\section{Shock--ISM coupling}
\label{sec:coupling}

Previous works found that feedback in M58 is driven by shocks of 170--440\,\kms\ in the ionised gas and 10--40\,\kms\ in the molecular gas \citepalias{Ogle2024,Lopez2025A&A...704A..88L}. Here, we constrain the fraction of shock energy that each phase retains as kinetic energy, independently of the shocks' origin. We detail our methods in App.~\ref{app:method}.

Briefly, we calculated the kinetic energy as $E_{\rm kin}^{\rm obs}=\frac{1}{2}M\left[(v_{\rm res}/\sin i)^2+3\sigma^2\right]$, where $v_{\rm res}$ is the residual velocity after subtracting rotation and bar streaming \citep{Kine2006MNRAS.366..787K}, $\sigma$ is the velocity dispersion corrected for instrumental broadening and beam smearing, and the factor of three assumes isotropic turbulence. We derived the warm \ch{H2} mass above 100\,K from its pure rotational ladder \citepalias{Lopez2025A&A...704A..88L}; cold molecular mass from CO(1--0), assuming $\alpha_{\rm CO}=4\,\Msun\,({\rm K\,km\,s^{-1}\,pc^2})^{-1}$ \citep{Bolatto2013ARA&A..51..207B}; and the ionised-gas mass from neon lines present in MIRI/MRS. Figure~\ref{fig:observables} shows the mass, $v_{\rm res}$, and $\sigma$ maps for each gas phase.

To model the injected energy, $E_{\rm kin}^{\rm model}$, we assumed a single shock expanding through the bubble, where ionised gas sets the driving pressure, with shocks of $v_{\rm s}$\,$\simeq$\,$200$\,\kms\ propagating into gas with a density of $n$\,$\simeq$\,$100$\,cm$^{-3}$. Shocks driven by the same pressure conserve the momentum flux ($\rho v_{\rm s}^2$), slowing to $\sim$32\,\kms\ in denser molecular gas ($n$\,$\simeq$\,$1000$\,cm$^{-3}$), which is within the range of the non-dissociative C-type shocks that heat the warm \ch{H2} \citepalias{Lopez2025A&A...704A..88L}. Keeping the molecular shocks below 40\,\kms\ limits the ionised ones to $\lesssim$$\,$250\,\kms, so we adopted 200\,\kms\ and used 170--250\,\kms\ for the uncertainties. These speeds agree with the analytical model of \citet{Perucho2024A&A...684A..45P}. Over the bubble dynamical age (5--8\,Myr; Sect.~\ref{sec:hot}), a jet with $P_{\rm jet}$ inflates a bubble of comparable size (1.4--2.9\,kpc) that expands laterally at 130--260\,\kms\ (App.~\ref{app:sens}). The Rankine--Hugoniot conditions give the gas equal kinetic and thermal energies; the heat is radiated, and the kinetic energy, which feeds both bulk and turbulent motions, depends on the driving pressure and the volume rather than its density (Eq.~\ref{eq:emodel}). To compare with the observations, for each pixel, we summed the model energy over the path length through the gas layer inside the bubble ($|Z|$\,$\le$\,$100$\,pc). Efficiencies scale as $1/(n_{\rm ion}v_{\rm s}^2)$ and inversely with layer thickness, independently of molecular density or bubble size (App.~\ref{app:sens}).

\begin{figure}[t]
\centering
\includegraphics[width=\columnwidth]{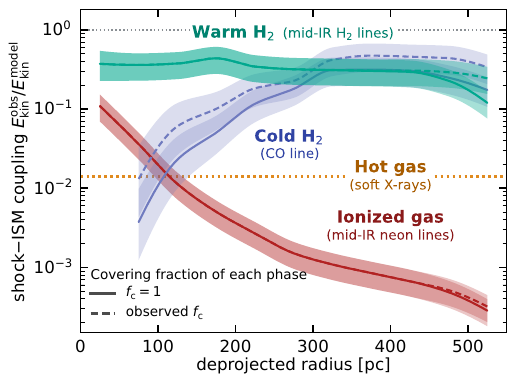}
\caption{Shock--ISM coupling efficiency in de-projected rings for $f_{\rm c}=1$ (solid line) and the observed covering fractions (dashed line). Bands include the observational uncertainties and the range of shock speeds. Dotted lines mark $\varepsilon=1$ (grey) and the $\varepsilon$ for hot gas within 550\,pc (orange).}
\label{fig:coupling}
\end{figure}

We considered two covering fractions: $f_{\rm c}=1$, with each phase present across the whole aperture, and the observed one, with the fraction of the area where each phase is detected (0.87, 0.61, and 0.97 for the warm, cold, and ionised gas). Figure~\ref{fig:coupling} shows the coupling efficiency, $\varepsilon=E_{\rm kin}^{\rm obs}/E_{\rm kin}^{\rm model}$, in de-projected rings within $R<550$\,pc (the extent of the MIRI/MRS mosaic), while Table~\ref{tab:budget} presents the integrated values.

\begin{table}[t]
\caption{Energy budget within the de-projected central 550\,pc.}
\label{tab:budget}
\centering
\small
\setlength{\tabcolsep}{3.5pt}
\begin{tabular}{lccccc}
\hline\hline
Phase & Mass & $E_{\rm kin}^{\rm obs}$ & $E_{\rm kin}^{\rm model}$ & $f_{\rm c}^{\rm obs}$ & $\varepsilon$ \\
 & [$10^5$\,$\Msun$] & [$10^{54}$\,erg] & [$10^{54}$\,erg] & & \\
\hline\\[-0.2cm]
Hot gas$^{(a)}$ & $14\pm2$ & $4.3^{+0.5}_{-0.6}$\,$^{(b)}$ & $305^{+172}_{-85}$ & 1 & $0.014^{+0.008}_{-0.006}$ \\[0.1cm]
Warm \htwo  & $642\pm1$ & $21.8\pm0.1$ & $69^{+39}_{-19}$ & 0.87 & $0.32^{+0.12}_{-0.11}$ \\[0.1cm]
Cold \htwo  & $1860\pm20$ & $16.9^{+0.3}_{-0.5}$ & $48^{+27}_{-13}$ & 0.61 & $0.35^{+0.14}_{-0.13}$ \\[0.1cm]
Ionised     & $1.30\pm0.01$ & $0.20\pm0.01$ & $62^{+35}_{-17}$ & 0.97 &$0.0032^{+0.0012}_{-0.0011}$ \\[0.1cm]
\hline
\end{tabular}
\tablefoot{Reported $E_{\rm kin}^{\rm model}$ and $\varepsilon$ are for $f_{\rm c}^{\rm obs}$; for $f_{\rm c}=1$, divide $E_{\rm kin}^{\rm model}$ (multiply $\varepsilon$) by $f_{\rm c}^{\rm obs}$. $^{(a)}$~Within $R<550$\,pc over the full bubble height; the other phases fill the disc layer ($|Z|\le100$\,pc). $^{(b)}$~Thermal energy.}
\end{table}

The molecular gas retains 28--32\% (warm) and 21--35\% (cold) of the shock energy, contrasting with just 0.3\% for ionised gas. These values assume $n_{\rm ion}=100$\,cm$^{-3}$; energy conservation allows densities down to 50--80\,cm$^{-3}$ (App.~\ref{app:sens}), which would raise the molecular efficiencies by up to a factor of two but leave their contrast with the ionised gas unchanged. The covering fraction matters mostly for the clumpy cold gas. Across most radii, warm-\ch{H2} efficiency remains stable at 0.3--0.4. In contrast, cold-gas efficiency rises from low values within 150\,pc to 0.3--0.5 along the dust lanes, whereas ionised-gas efficiency declines from 0.1 near the AGN to $3\times10^{-4}$ at 500\,pc. In the central kiloparsec, each molecular phase contains $\sim$$2\times10^{55}$\,erg of kinetic energy, exceeding the hot-gas thermal energy by four to five times, while the ionised gas holds merely 5\% of the hot-gas thermal energy.

\vspace{-1em}

\section{Discussion}
\label{sec:discussion}

\paragraph{Where the energy goes.} Energy deposited in the disc of M58 settles predominantly into molecular turbulence, suppressing star formation (as reported by \citetalias{Ogle2024}). Although ionised and molecular phases experience identical driving pressure, their contrast reflects mass: Ionised gas has a higher velocity dispersion ($\sigma$\,$\simeq$\,$200$\,\kms) but 500--1500 times less mass. Ionised gas is the only phase whose $\sigma$ increases along the bubble axis (Fig.~\ref{fig:observables}), making it the clearest kinematic tracer of the local outflows found in the inner disc \citepalias{Ogle2024,Lopez2025A&A...704A..88L}. Yet an energy budget based on this phase alone underestimates total kinetic energy, as the energy stored in molecular gas is two decades larger. 

\vspace{-1em}
\paragraph{Warm and cold molecular gas.} Warm \ch{H2} ($>$\,$100$\,K) has only a third (34\%) of the CO-based molecular mass but comparable kinetic energy because its mean velocity dispersion is about twice as high ($\sim$100 versus $\sim$50\,\kms). Moreover, diffuse warm \ch{H2} extends into regions not traced by the denser CO-emitting gas, potentially making it more sensitive to turbulence driven by the shocks. Above 200\,K, the warm-cold ratio drops to 2.6\%, slightly exceeding the 1--2\% reported for luminous AGN \citep{RamosAlmeida2025A&A...698A.194R}.

\vspace{-1em}
\paragraph{Heating without removal.} Non-rotational molecular gas velocities ($\sim$40--50\,\kms, Fig.~\ref{fig:observables}) remain too low to unbind the bulk of the gas, and the dust lanes across the bubble appear heated without showing clear dynamical disruption. The H$\alpha$ rim (Fig.~\ref{fig:multiphase}f) reaches the bar's outer inner Lindblad resonance ($\sim$1.3\,kpc), where the bubble may compress bar-supplied gas as the bar continues driving inflow along the dust lanes \citep{GarciaBurrillo2009A&A...496...85G}. Thus, the AGN gently shocks and heats its fuel supply without halting the inflow, consistent with low-accretion AGN that retain their central molecular reservoirs \citep{Garcia2024A&A...689A.347G}.

\vspace{-1em}
\paragraph{Feedback efficiency.} Relative to the jet power, the coupling in M58 is modest. Turbulence decays in about the time needed to cross the 200\,pc-thick gas layer (2--4\,Myr at $\sigma$\,$\simeq$\,$50$--100\,\kms), so sustaining the molecular turbulence requires $\sim$$5\times10^{41}$\,erg\,s$^{-1}$, only 2--3\% of $P_{\rm jet}$, comparable to the 0.1--5\% of the AGN luminosity carried by observed outflows \citep{2018NatAs...2..198H} and to the 4\% of the jet power in ESO\,420-G13 \citep{JAFO2026A&A...714A.139F}. It is enough to power the \ch{H2} and ionised-line emission within 550\,pc ($8\times10^{40}$\,erg\,s$^{-1}$; Appendix~\ref{app:method}), which radiates only 0.4\% of $P_{\rm jet}$, whereas in 3C\,305 the line emission accounts for nearly all of it \citep{Sebastian2026ApJ..1006..247S}. Geometry may explain why M58 radiates so little and keeps its gas, unlike 3C\,305, ESO\,420-G13, and B2\,0258+35. The jets of the latter are compact or inclined towards the disc, whereas the jet escapes in M58, leaving only lateral shocks to act on the disc. This is similar to the case of NGC\,3100, where the jet also excites the molecular gas and barely alters its kinematics \citep{Ruffa2022MNRAS.510.4485R,Mukherjee2025Galax..13..102M}.

Relative to the shocks, however, the coupling into the molecular phase is high (20--35\%). Normalising to observed shocks rather than jet power makes this efficiency largely independent of the driver. The method can thus be applied to other galaxies and used to calibrate how sub-grid feedback prescriptions distribute energy among gas phases.

\vspace{-1em}
\paragraph{Caveats.} Across all tested assumptions, AGN-shock coupling into the molecular phase remains far more efficient than into the ionised phase (Appendix~\ref{app:sens}). Although the kinematics of CO and warm \ch{H2} reveal distinct behaviours, even when assuming that the CO-based mass already encloses the warm \ch{H2} mass (34\% of it), the cold-gas efficiency drops by only one third, leaving warm \ch{H2} as the most efficiently coupled phase. The principal limitation of this work is the spatial coverage, as the MIRI/MRS mosaic covers only half of the bubble, and a complete energy budget requires wider integral-field maps across all the phases. What sustains the observed shock pressure across the inner disc remains an open question. A cocoon hotter than $\sim$\,$2\times10^{9}$\,K could fill the bubble at this pressure while remaining invisible to \textit{Chandra} \citep{Sebastian2026ApJ..1006..247S}, but it would take about all the jet energy released over the bubble's age (Appendixes~\ref{app:xray} and \ref{app:sens}). The pressure must therefore be local since the jet thrust reaches it only near the jet path (Appendix~\ref{app:sens}), and jet plasma leaking sideways through low-density channels in the disc could extend it \citep{Mukherjee2025Galax..13..102M}, as the swirling LOFAR features $\sim$5\,kpc northeast of the nucleus, beyond the bubble, may suggest \citep{VICTORIA2023A&A...676A..24E}. The efficiencies do not depend on this since the model takes the pressure from the observed shocks.

\vspace{-1em}
\section{Conclusions}
\label{sec:conclusions}

M58 illustrates gentle feedback in action. Its weak jet escapes the galaxy, while lateral shocks inflate an adiabatic bubble of hot gas, whose pressure falls short of driving the observed shocks, which must be driven locally by the jet. Although the bubble enthalpy matches only $\sim$0.5\% of the jet energy, the shocks couple efficiently to molecular gas (20--35\%, compared with just 0.3\% for ionised gas). The result is a disc whose molecular gas is stirred and heated rather than expelled in a large-scale outflow.

Because low-accretion AGN dominate the population, this form of gentle feedback may operate in many galaxies for most of their black holes' lives yet remain hidden in studies based on ionised gas alone. Warm \ch{H2} is a useful tracer of gentle feedback, as it serves as a primary coolant in shocks and traces both dense and diffuse gas. Studying its pure rotational lines across the AGN population is therefore essential to quantifying how low-accretion feedback impacts the molecular gas.

\begin{acknowledgements}
We kindly thank Dr. Fernández Ontiveros and Dr. Perucho for discussion on this work. IEL acknowledges support from the INAF-OAS Cassini Fellowship. IEL and MB acknowledge funding from the EU Horizon 2020 Marie Skłodowska-Curie "BiD4BESt" grant No. 860744. EB acknowledges funding through the INAF Ricerca Fondamentale 2024 program (GO grant ``A JWST/MIRI MIRACLE: Mid-IR Activity of Circumnuclear Line Emission'' and RSN1 mini-grant 1.05.24.07.01). GC acknowledges financial support from NASA via the grants GO4-25061X and GO5-26075X. The X-ray data used in this paper are included in the Chandra Data Collection 765:~\href{https://doi.org/10.25574/cdc.765}{doi:10.25574/cdc.765}. The HST and JWST data used in this paper can be found in MAST: \href{https://doi.org/10.17909/myf0-2684}{doi:10.17909/myf0-2684}.
\end{acknowledgements}

\bibliographystyle{aa}
\bibliography{references}

\begin{appendix}
\nolinenumbers

\section{Data processing and analysis}
\label{app:xray}

\paragraph{Images and datacubes.} The JWST imaging (MIRI F1130W, NIRCam F212N and F200W) and integral-field spectroscopy (NIRSpec and MIRI/MRS) belong to programme 3671 (PI: López) and were reduced as described in \citetalias{Lopez2025A&A...704A..88L}. We deconvolved the F1130W image with five iterations of the Richardson--Lucy algorithm. The CO(1--0) datacube (ID: 2022.1.00360.S, PI: Koda; \citealt{Lee2026ApJ..1001...33L}) is the primary-beam-corrected product of the ALMA pipeline, retrieved from the ALMA archive, with a $1\farcs9\times1\farcs7$ beam. The HST/WFC3 images (ID: 17502, PI: Thilker; \citealt{Chandar2025AJ....169..150C}) are the calibrated, drizzled products from the Mikulski Archive for Space Telescopes. We subtract the stellar continuum from the narrow-band images using NIRCam F200W for F212N and a combination of WFC3 F555W and F814W for F657N. We register all datasets to a common reference frame, adopting the e-MERLIN radio core as the AGN position \citepalias{Lopez2025A&A...704A..88L}. We also reanalyse the Chandra/ACIS-S observation (ID: 807, PI: Eracleous; \citealt{2002ApJ...565..108E}) and the VLA 6\,GHz B-array map (ID: 20A-272, PI: Ogle; \citetalias{Lopez2025A&A...704A..88L}), as described below.

\begin{figure}[h]
\centering
\includegraphics[width=\columnwidth]{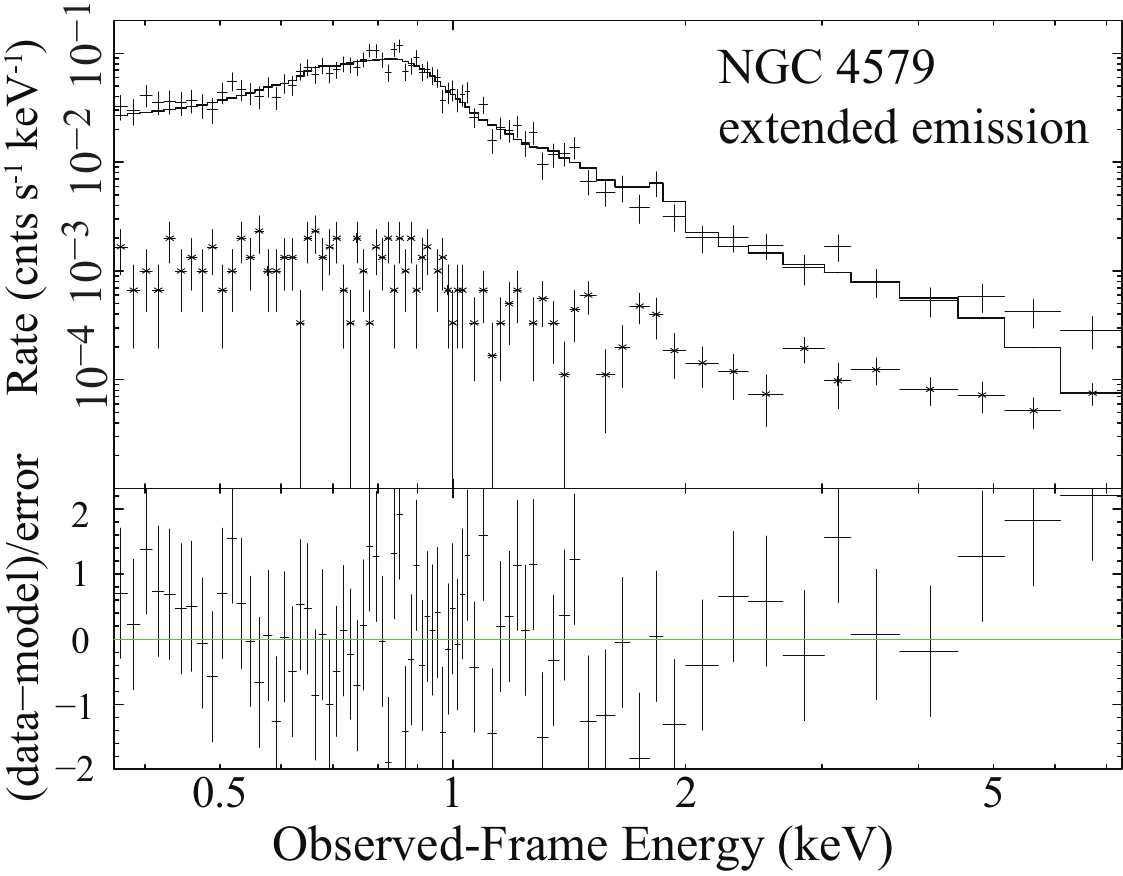}
\caption{Chandra/ACIS-S spectrum of the diffuse emission within the bubble footprint (crosses), the background level (asterisk), and the best-fitting model, an absorbed power law plus two \textsc{apec} plasmas (Table~\ref{tab:xfit}). Bottom: residuals in units of the uncertainties.}
\label{fig:xspec}
\end{figure}

\paragraph{X-rays.} We extracted the extended-emission spectrum from the Chandra ACIS-S observation using \textsc{specextract} with responses weighted for extended emission. The extraction region was an elliptical aperture matching the bubble footprint (Fig.\,\ref{fig:multiphase}), where we excluded the central 5\arcsec, point-like sources, and the readout streak, resulting in $\sim$1700 counts in the 0.5--2\,keV band. We identified point sources with \textsc{wavdetect} on the 0.5--7\,keV image (wavelet scales of 1--2 pixels, threshold $10^{-6}$), which recovered the three compact sources excluded from the spectrum. Detections at larger wavelet scales were inspected visually and kept, since they were associated with extended emission. We fitted the 0.35--7.5\,keV spectrum in \textsc{xspec} \citep{arnaud1996_xspec}; above 7.5\,keV the background dominates. A power law plus two \textsc{apec} thermal components at solar abundance, absorbed by a Galactic column of $3.1\times10^{20}$\,cm$^{-2}$, yields a good fit ($\chi^2/{\rm dof}=66.8/69$; Fig.~\ref{fig:xspec}, Table~\ref{tab:xfit}). Replacing the power law with a third thermal component fits worse ($\chi^2/{\rm dof}=73.2/69$) and leaves its temperature unconstrained ($kT=9^{+70}_{-3}$\,keV). Because the power law dominates above 2\,keV, we map the hot gas using the 0.5--2\,keV band.

We derived the emission measure of each component from its \textsc{xspec} normalization, ${\rm EM}=\int n_{\rm e}n_{\rm H}\,{\rm d}V=10^{14}\,4\pi D_{\rm A}^2(1+z)^2\,{\rm norm}$, and converted it into electron densities using ${\rm EM}=n_{\rm e}n_{\rm H}V_{\rm s}$, where $V_{\rm s}$ is the model bubble volume projected within the extraction region, adopting $n_{\rm e}=1.2\,n_{\rm H}$ and pressure equilibrium between the thermal components, in which the 0.76\,keV gas fills 89\% of the volume. Lower metallicities would increase density estimates by up to a factor of 1.7, while a filling factor $f<1$ would increase them as $f^{-1/2}$ and reduce the mass and thermal energy as $f^{1/2}$. We adopt $f=1$, as the surface brightness decreases outward within the bubble as expected for a uniformly filled ellipsoid. Our thermal energy lies between those obtained from the solar- and free-abundance fits of \citet{2002ApJ...565..108E} ($1.2$--$2.2\times10^{55}$\,erg, rescaled to 21\,Mpc and our volume). Using the bolometric cooling function for a solar-abundance plasma from AtomDB \citep[$\Lambda=4.5$ and $4.3\times10^{-23}$\,erg\,cm$^{3}$\,s$^{-1}$ at 0.25 and 0.76\,keV;][]{Foster2012ApJ...756..128F}, the bubble cools in 35--70\,Myr; the 0.25\,keV gas cools faster ($\sim$7\,Myr) but holds only 11\% of the thermal energy.

\begin{table}[h]
\caption{Chandra fit of the diffuse emission properties.}
\label{tab:xfit}
\centering
\small
\begin{tabular}{ll}
\hline\hline
Parameter & Value \\
\hline
$kT_1$, $kT_2$ [keV] & $0.25\pm0.04$, $0.76\pm0.07$ \\
norm$_1$, norm$_2$ [$10^{-5}$] & $2.3\pm0.7$, $2.0\pm0.5$ \\
$\Gamma$ & $1.88\pm0.13$ \\
$\chi^2$ / dof & 66.8 / 69 \\
$F_{0.5-2}$, $F_{2-10}$ [erg\,s$^{-1}$\,cm$^{-2}$] & $1.26\times10^{-13}$, $6.5\times10^{-14}$ \\
\hline
$n_{\rm e}$ [cm$^{-3}$] & 0.14 / 0.05 \\
$P/k$ [K\,cm$^{-3}$] & $7.8\times10^{5}$ \\
$M_{\rm hot}$ [$\Msun$] & $5.5\times10^{6}$ \\
$E_{\rm th}$ [erg] & $1.6\,(1.4$--$1.8)\times10^{55}$ \\
$\frac{5}{2}PV$ [erg] & $2.7\times10^{55}$ \\
$t_{\rm cool}$ [Myr] & 35--70 \\
$\frac{5}{2}PV/t_{\rm dyn}$ [erg\,s$^{-1}$] & $1.1\times10^{41}$ \\
\hline
\end{tabular}
\tablefoot{Errors at 90\% confidence. Normalizations of the \textsc{apec} components in \textsc{xspec} units. Derived quantities for the whole bubble; $t_{\rm cool}$ ranges from the two-component to the 0.76\,keV-only estimate.}
\end{table}

The power-law component has $L_{2-10}\simeq3.3\times10^{39}$\,erg\,s$^{-1}$. Although the excluded 5\arcsec\ radius encloses $\gtrsim$98\% of the nuclear point-spread function (Chandra Proposers' Observatory Guide\footnote{\url{https://cxc.harvard.edu/proposer/POG/}}), the nucleus is $\sim$100 times brighter than the power-law component \citep{2002ApJ...565..108E}, making its remaining wings comparable to it. We thus attribute the power law to these wings, as supported by its photon index ($\Gamma=1.88\pm0.13$), equal to that of the pile-up-corrected nucleus ($1.88\pm0.03$; \citealt{2002ApJ...565..108E}), and to unresolved low-mass X-ray binaries. The power law also constrains any hotter gas: a cocoon filling the bubble at the pressure of the post-shock ionised gas ($P/k\simeq2\times10^{8}$\,K\,cm$^{-3}$) would emit more 2--10\,keV bremsstrahlung (including relativistic corrections) than observed unless $T\gtrsim(1.5$--$2)\times10^{9}$\,K. Such a cocoon would store $1.5PV\simeq5\times10^{57}$\,erg, roughly the total jet energy released over the bubble age ($P_{\rm jet}t_{\rm dyn}\simeq3$--$5\times10^{57}$\,erg).

\paragraph{Radio. } 
Karl G. Jansky Very Large Array (VLA) observations of M58 were carried out at C-band ($4$--$8\,\mathrm{GHz}$) in the B-configuration on June 30, 2020 (project ID: 20A-272). The total on-source time for these single-pointing observations was $1.8\,\mathrm{h}$. The raw visibilities were calibrated using CASA version 6.6.6-18 and the NRAO VLA calibration pipeline version~2025.1.0.36. We used 3C\,286 for flux-density, delay, and bandpass calibration, and J1239+0730 was used as the phase calibrator.

The data from antenna ea06 were flagged due to RFI during the automated flagging procedure that ran after the calibration pipeline. Spectral window 30 was also flagged, so we used 31 spectral windows for the final imaging. Four rounds of phase-only self-calibration were carried out using solution intervals of 120, 60, 30, and 15~s. We had also conducted one round of amplitude and phase self-calibration, although there was no improvement in the image quality.

For the radio continuum imaging, we used CASA task `tclean' with multi-term multi-frequency synthesis using two Taylor terms, multiscale deconvolution, Briggs weighting with robust~$=0.5$, and $w$-projection. The final image has a $1\farcs11\times0\farcs95$ beam (PA\,$=23\degr$) and an rms of 4.1\,$\mu$Jy\,beam$^{-1}$.

\section{Shape of the bubble}
\label{app:shape}

We measure the profile of the structure in the large-scale soft X-ray, 6\,GHz, and H$\alpha$+[N\,{\sc ii}] images (Fig.~\ref{fig:multiphase}a,b,f) by fitting an ellipse centred on the AGN. Along radial cuts spaced by 5$\degr$ in azimuth, we marked the outer edge following the brightness emission peak for radio and H$\alpha$, and the radius where the diffuse X-ray emission drops halfway from its value inside the structure to the background. We masked the X-ray nucleus, point sources, readout streak, and radio emission within 20$\degr$ of the jet axis. Uncertainties account for image noise, azimuthal bootstrapping, and variations in smoothing and emission thresholds.

All three tracers agree on the bubble's orientation. The X-rays yield PA\,$=57.7\pm3.8\degr$ and $b/a=0.63\pm0.09$, radio emission gives $54.6\pm5.1\degr$ and $0.44\pm0.09$, and H$\alpha$ yields $58.8\pm8.3\degr$ and $0.58\pm0.11$. Their weighted mean (PA\,$=56.8\pm2.8\degr$, $b/a=0.55\pm0.06$), de-projected with the disc geometry (Sect.~\ref{sec:data}), gives $b/a=0.55\pm0.07$ in the disc plane. The adopted model bubble projects to PA\,$=56.9\degr$ and $b/a=0.66$, matching the X-ray footprint closely. While the vertical semi-axis $c$ cannot be directly constrained, at a fixed projection of PA\,$=57\degr$, a taller bubble would yield a rounder projected axial ratio ($b/a=0.65$ for $c\le0.5$\,kpc, $0.68$ for $c=1$\,kpc, and $0.75$ for $c=a$). The observed outline therefore favours a flattened geometry with $c\lesssim1$\,kpc, motivating our choice of $c=0.5$\,kpc.

The large-scale stellar bar aligns with this same orientation (PA\,$=56\pm5\degr$; \citealt{GarciaBurrillo2009A&A...496...85G}). Isophotes of the HST F814W image trace the bar at 3--4.5\,kpc (PA\,$\simeq60\degr$, $b/a\simeq0.53$), but inside the bubble the stellar light remains nearly circular in the disc plane ($b/a\simeq0.84$), confirming that the structure's elongation does not stem from stars or their gravitational potential. Neither bar-driven inflow ($\lesssim$1.5\,$\Msun$\,yr$^{-1}$; \citealt{GarciaBurrillo2009A&A...496...85G}) nor the weak star formation ($<$0.03\,$\Msun$\,yr$^{-1}$; \citetalias{Ogle2024}) can supply the $\sim$$10^{41}$\,erg\,s$^{-1}$ required to heat the gas to 0.8\,keV (Sect.~\ref{sec:hot}), let alone the $5\times10^{41}$\,erg\,s$^{-1}$ that sustains the molecular turbulence (Sect.~\ref{sec:discussion}), and the bar cannot power the warm \ch{H2} emission \citepalias{Lopez2025A&A...704A..88L}.

\section{Energetics and shock model}
\label{app:method}

\paragraph{Masses.} We derive the warm \ch{H2} mass pixel by pixel from the JWST rotational ladder (MIRI/MRS S(1)--S(8) and NIRSpec S(9)--S(15)) using a modified power-law temperature distribution (\citealt{2016ApJ...830...18T}; \citetalias{Lopez2025A&A...704A..88L}) integrated down to $T_{\rm low}=100$\,K. Because mass estimates are sensitive to low excitation temperatures, we compare our results with the total warm mass derived by incorporating nuclear S(0) flux from Spitzer \citepalias{Ogle2024}, finding agreement within $\sim$7\%. To derive the cold molecular mass, we convert the CO(1--0) intensity to brightness temperature for the synthesized beam and adopt $\alpha_{\rm CO}=4\,\Msun\,({\rm K\,km\,s^{-1}\,pc^2})^{-1}$ \citep{Bolatto2013ARA&A..51..207B}. We discuss alternative choices for $\alpha_{\rm CO}$ in Appendix~\ref{app:sens}. To derive the ionised-gas mass, we use the combined [Ne\,{\sc ii}] and [Ne\,{\sc iii}] line fluxes via
\begin{equation}
M_{\rm ion}=\frac{1.33\,m_{\rm p}\,4\pi D^2\,(F_{\rm [Ne\,II]}+F_{\rm [Ne\,III]})}{{\rm [Ne/H]}\,n_{\rm e}\,(f_{\rm Ne^{+}}\gamma_{\rm [Ne\,II]}+f_{\rm Ne^{2+}}\gamma_{\rm [Ne\,III]})},
\end{equation}

with ${\rm [Ne/H]}=1.15\times10^{-4}$ and $n_{\rm e}=10^3$\,cm$^{-3}$, corresponding to the density of the compressed post-shock gas. We compute ionic fractions pixel by pixel from the [Ne\,{\sc iii}]/[Ne\,{\sc ii}] ratio using the photoionization calibration of \citet{Zhuang2019ApJ...873..103Z}, which yields median values of $f_{\rm Ne^{+}}\simeq0.70$ and $f_{\rm Ne^{2+}}\simeq0.24$. Line emissivities were calculated using \textsc{PyNeb} \citep{PyNeb2015A&A...573A..42L} at $8\times10^3$\,K; increasing this temperature up to $8\times10^4$\,K changes the emissivities by only 3\%. Because Ne$^{+}$ and Ne$^{2+}$ account for virtually all neon in the \citet{Zhuang2019ApJ...873..103Z} models, neutral neon is negligible. We exclude [Ne\,{\sc v}] and [Ne\,{\sc vi}], which appear only in pixels near the AGN and trace AGN photoionization \citep{Nischal.subm}. Furthermore, the jet-driven shocks measured here are unlikely to produce Ne$^{3+}$ or higher ions, which require ionization potentials $\ge63$\,eV. 

\paragraph{Kinematics.} We decompose the velocity field of each gas phase with \textsc{kinemetry} \citep{Kine2006MNRAS.366..787K} at fixed position angle and inclination. We adopt the third-order model, which includes rotation, radial flows, and the bar-driven $m=3$ term, and use its residual $v_{\rm res}$ as the non-rotational velocity. Velocity fields for warm \ch{H2} and ionised gas represent flux-weighted line means after removing per-line zero-point offsets (a few tens of \kms\ between MIRI and NIRSpec bands). Residual bar streaming would not change our results, since bulk motions carry only 6\%, 16\%, and 0.7\% of the kinetic energy of the warm, cold, and ionised gas, and adding back every non-circular term of the model raises it by at most 17\%. Velocity dispersions are flux-weighted second moments corrected for the instrumental line spread function \citep{Argyriou2023A&A...675A.111A}. We mask the unresolved nucleus (0\farcs2 for JWST, 0\farcs5 for ALMA).

\begin{figure*}
\centering
\includegraphics[width=\textwidth]{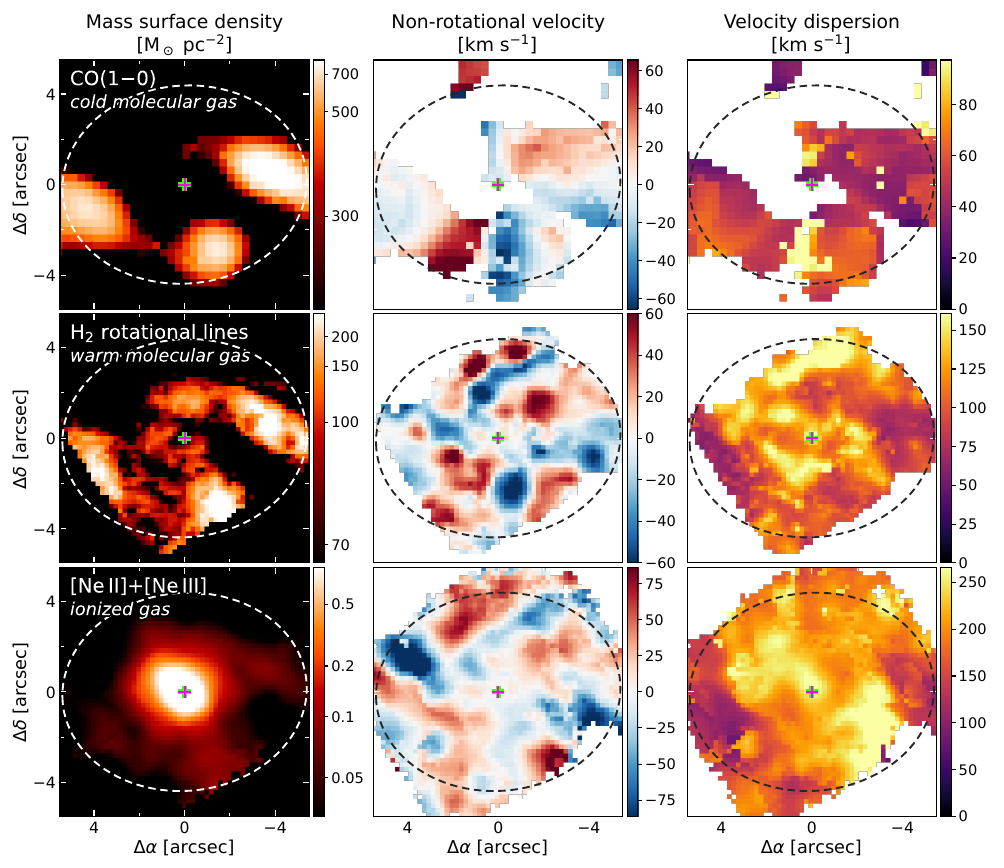}
\caption{Observed quantities used to calculate the observed kinetic energy for cold molecular gas (top; CO(1--0) from ALMA), warm molecular gas (middle; \htwo\ rotational lines from JWST), and ionised gas (bottom; [Ne\,{\sc ii}]+[Ne\,{\sc iii}], from JWST). Left: mass surface density. Centre: non-rotational velocity, representing the line-of-sight velocity after subtracting a model of rotation and bar-driven motions. Right: velocity dispersion corrected for instrumental line broadening. The dashed ellipse marks the 550\,pc de-projected aperture of the energy budget, and the cross denotes the AGN position.}
\label{fig:observables}
\end{figure*}

\paragraph{Kinetic energy.} We de-project the residual velocity into the disc plane using $1/\sin i$. For motion within the disc at an angle $\phi$ relative to the minor axis, this yields $v_{\rm plane}\cos\phi\le v_{\rm plane}$; unlike full de-projection, this formulation never diverges, avoiding pixel exclusion. The kinetic energy of each pixel is
\begin{equation}
E_{\rm kin}^{\rm obs}=\tfrac{1}{2}M\left(\frac{v_{\rm res}}{\sin i}\right)^{2}
+\tfrac{1}{2}M\,3\left[\sigma^{2}-\sigma_{\rm beam}^{2}\right]_{+},
\end{equation}
where the factor 3 assumes isotropic turbulence and $\sigma_{\rm beam}=|\nabla v_{\rm model}|\,\theta_{\rm PSF}/2.355$ corrects for beam smearing, with $v_{\rm model}$ representing the kinemetry model and $\theta_{\rm PSF}$ the PSF or beam FWHM. This correction ranges from 10--20\,\kms, which is small relative to the observed 50--230\,\kms.

\paragraph{Shock model.} The model follows a shock as it sweeps through the disc's gas layer inside the bubble. We derive the driving pressure from the ionised gas: shocks with $v_{\rm s}=200$\,\kms\ propagating into gas with $n=100$\,cm$^{-3}$ ($\mu=0.61$) carry a momentum flux $P_{\rm ram}=\rho_0v_{\rm s}^2$, yielding $P_{\rm ram}/k\simeq3\times10^{8}$\,K\,cm$^{-3}$. Optical line ratios allow $v_{\rm s}=170$--440\,\kms\ \citepalias{Ogle2024}, but molecular shocks slower than 40\,\kms\ \citepalias{Lopez2025A&A...704A..88L} constrain the speed to $\lesssim$250\,\kms; we therefore adopt 170--250\,\kms\ as the uncertainty range. Shocks driven by a single pressure into phases of different density carry identical momentum flux \citep{McKee1975ApJ...195..715M}, so the molecular shocks have $v_{\rm s}\simeq32$\,\kms\ at $n=10^3$\,cm$^{-3}$ ($\mu=2.33$). Matching post-shock pressures, $2P_{\rm ram}/(\gamma+1)$, alters this speed by just 5\%. The strong-shock jump conditions below hold well for our model since the Mach numbers for the ionised phase are $\sim$11--17 (assuming a sound speed $\simeq15$\,\kms\ at $10^4$\,K), keeping finite-Mach corrections to $E_{\rm kin}^{\rm model}$ below 5\%.

The shock accelerates gas to $v_{\rm post}=2v_{\rm s}/(\gamma+1)$, with $\gamma=5/3$ for ionised gas and $7/5$ for molecular gas, with an equal amount of thermal energy, which radiative shocks dissipate via line emission. The kinetic energy injected into a phase with pre-shock density $\rho_0$ occupying a volume fraction $f_V$ over volume $V$ is

\begin{equation}
E_{\rm kin}^{\rm model}=\tfrac{1}{2}f_V\rho_0 V v_{\rm post}^{2}
=\frac{2}{(\gamma+1)^2}\,f_V\,V\,P_{\rm ram},
\label{eq:emodel}
\end{equation}

which depends on the driving pressure and volume, but not on the density. Because both shocks are radiative, cooling compresses the gas further, driving motions up to $v_{\rm s}$ rather than $v_{\rm post}$. Since this compression depends on the unknown magnetic field strength, we retain the adiabatic jump condition; for compression factors $\ge10$, the radiative case would increase $E_{\rm kin}^{\rm model}$ by factors of 1.2--1.8, comparable to the scatter from the range of shock speeds (Appendix~\ref{app:sens}).

The model assumes a gas disc layer of $|Z|\le100$\,pc inside the bubble. Within $R<550$\,pc, the bubble encloses this entire layer, so at each pixel, the model integrates the energy density along the line-of-sight path through the layer, computed on the grid of each tracer. The model energy per pixel is therefore uniform, so the radial profile of $\varepsilon$ follows the mass surface density of each phase, weighted by its specific kinetic energy. The efficiencies thus depend on the thickness of the layer but not on the size or shape of the bubble, which enter only for the hot-gas energetics.

\paragraph{Covering fraction.} We evaluate $f_V$ using two covering fraction values: $f_{\rm c}=1$ and the observed $f_{\rm c}$, defined as the fraction of the area over which each phase is detected, summing the model only over those pixels. Because warm \htwo\ and ionised gas cover nearly the entire aperture ($f_{\rm c}=0.87$ and $0.97$, respectively, with all gaps beyond 400\,pc, at the edges of the IFU maps), both choices yield efficiencies that agree within 15\%. In contrast, the clumpy cold gas has $f_{\rm c}=0.61$ ($\sim$0.3 within the inner 100\,pc), so adopting the observed $f_{\rm c}$ rather than unity changes its efficiency by a factor of 1.6. We notice that with the masses, volume, and densities used, the volume filling factor is much smaller: at $n=10^3$\,cm$^{-3}$, the molecular mass occupies only $\sim$2\% of the layer. A modeled single passage of a 32\,\kms\ shock would give these clouds 10--40 times less kinetic energy than observed. Consequently, the clouds must continuously extract energy from the surrounding driven flow, so the relevant volume is the region where each phase is present, traced by $f_{\rm c}$, rather than the volume the clouds fill.

\paragraph{Hot gas.} For Table~\ref{tab:budget} we apply Eq.~(\ref{eq:emodel}) with $\gamma=5/3$ and $f_V=1$ to the bubble volume within $R<550$\,pc over its full height (0.9\,kpc$^3$), yielding $3\times10^{56}$\,erg, and compare it with the thermal energy of the hot gas in the same volume. Because both quantities scale with volume, $\varepsilon_{\rm hot}=\frac{3}{2}P_{\rm hot}/[2(\gamma+1)^{-2}P_{\rm ram}]\simeq0.014$ expresses the pressure deficit from Sect.~\ref{sec:hot} as an energy ratio. This represents the hot gas fraction in the budget, and since the shocks heat gas to only $\sim$$5\times10^{5}$\,K, the observed hot gas must be heated directly by the jet.

\paragraph{Radiated power.} We measured line emission inside the same aperture: \ch{H2} S(1)--S(18) from the MIRI/MRS and NIRSpec maps, with S(0) estimated by the power-law model ($\sim$15\% of S(1)); [Ne\,{\sc ii}]+[Ne\,{\sc iii}] from MIRI/MRS; H$\alpha$+[N\,{\sc ii}] from WFC3, scaled by 1.43 to reflect total optical line emission using line ratios from \citetalias{Ogle2024}; and CO(1--0) from ALMA. Without extinction correction, the warm \ch{H2} radiates $3.1\times10^{40}$\,erg\,s$^{-1}$, the ionised gas $4.6\times10^{40}$\,erg\,s$^{-1}$ (of which $1.5\times10^{40}$\,erg\,s$^{-1}$ in neon lines), the hot gas $3.3\times10^{39}$\,erg\,s$^{-1}$, and the cold gas $\sim$$10^{37}$\,erg\,s$^{-1}$ in CO(1--0).

\section{Caveats and uncertainties}
\label{app:sens}

\paragraph{Jet budget.} Although our efficiencies were calculated without assuming a jet driver, the jet remains the only energy source capable of producing the observed feedback. The jet thrust, between $P_{\rm jet}/c$ and $2P_{\rm jet}/v_{\rm j}$ for a mass-loaded jet with $v_{\rm j}\simeq0.1c$, reaches $P_{\rm ram}$ only within $\sim$25--100\,pc of the jet path; distributed over the inner 550\,pc it yields $P/k\simeq5\times10^{5}$--$10^{7}$\,K\,cm$^{-3}$, confirming that shocks are driven locally. If all the jet power went into the internal energy of the bubble, its pressure would reach at most $P/k\le P_{\rm jet}t_{\rm dyn}/(kV)\simeq(2$--$4)\times10^{8}$\,K\,cm$^{-3}$ \citep{Perucho2024A&A...684A..45P}, similar to $P_{\rm ram}/k$, whereas the hot gas holds only 0.3\% of it. The same analytical model expands the bubble laterally to 1.4--2.9\,kpc at 130--260\,\kms\ within 5--8\,Myr for ambient densities of 1--10\,cm$^{-3}$, consistent with its size and the adopted shock speeds. Energetically, the model needs $(5$--$8)\times10^{55}$\,erg within 550\,pc, only $\sim$2\% of the total jet energy released over the bubble's lifetime.

\paragraph{Sensitivity to assumptions.} Adopting a lower CO-to-\ch{H2} conversion factor (e.g. $\alpha_{\rm CO}=0.8\,{\rm \Msun\,(K\,km\,s^{-1}\,pc^2)^{-1}}$, often used for turbulent nuclear gas; \citealt{Bolatto2013ARA&A..51..207B}) would reduce the CO-based molecular gas mass by a factor of five, bringing it below even the warm \ch{H2} mass above 100\,K, which is difficult to reconcile with CO tracing the bulk of the molecular gas. Conversely, the warm-\ch{H2} mass decreases by a factor of $\sim$10 if the power-law temperature distribution begins at 200\,K rather than 100\,K. Even under these alternative assumptions, the molecular gas retains 7--20 times more kinetic energy than the ionised gas. The driving pressure, $n_{\rm ion}v_{\rm s}^2$, scales all phases alike and leaves their ratios unchanged. At 200\,\kms, keeping each phase below unity in every ring requires $n_{\rm ion}\gtrsim50$\,cm$^{-3}$, and keeping their sum below unity requires 60--80\,cm$^{-3}$. At the density value assumed, at all allowed shock speeds (170--250\,\kms), no phase exceeds an efficiency of 0.7 in any ring. The sum across phases stays below 0.9 for $f_{\rm c}=1$; with the observed covering fractions it reaches $\sim$1.1 at 300--500\,pc for the slowest shocks (170\,\kms). Adopting other values for the thickness of the gas layer ($|Z|\le50$--200\,pc) changes all efficiencies by factors of 2 and 0.5, and one-dimensional instead of isotropic turbulence lowers them by 0.34--0.45. The assumption on the height of the bubble ($c=0.5$\,kpc) does not affect the coupling efficiencies. Instead, the hot-gas density and pressure scale as $c^{-1/2}$, whereas its mass, thermal energy, and enthalpy scale as $c^{1/2}$ (Appendix~\ref{app:xray}). Varying $c$ across $0.25$--$1$\,kpc therefore alters these properties by only $-$30\% to $+$40\%, but leaves the hot-gas thermal pressure consistently orders of magnitude below the shock pressure.

The assumed molecular density sets only the shock speed in the molecular phase: $10^3$\,cm$^{-3}$ gives 32\,\kms, within the expected range 10--40\,\kms\ of the C-type shocks \citepalias{Lopez2025A&A...704A..88L}, whereas $10^2$\,cm$^{-3}$ would give 100\,\kms. The ionised mass scales as $1/n_{\rm e}$: for the pre-shock density, $10^2$\,cm$^{-3}$, the ionised-gas efficiency would be ten times higher, yet still about ten times below that of the molecular gas.  Without the turbulent term ($\sigma$), the bulk motions alone give 6, 16, and 150 times less energy for the cold, warm, and ionised gas, increasing the contrast between the efficiencies for the molecular and ionised gas. Subtracting in quadrature a pre-shock dispersion of 10--20\,\kms\ lowers the kinetic energies by 3--12\% (cold), 1--4\% (warm), and $<$1\% (ionised).

\paragraph{Uncertainties.} We propagate the measurement uncertainties with 400 Monte Carlo realizations (16th--84th percentiles in Table~\ref{tab:budget}), each adding spatially correlated noise matching the resolution element to mass, velocity, and dispersion maps. For the warm \htwo\ we propagate the line uncertainties through the power-law fit at fixed $T_{\rm low}$, which gives a median mass uncertainty of 1\%. The shaded bands of Fig.~\ref{fig:coupling} combine these propagated errors with the 170--250\,\kms\ range of shock speeds.

\end{appendix}

\end{document}